\documentclass[5p,times,procedia]{elsarticle}
\usepackage{ecrc}

\volume{00}
\firstpage{1}
\journalname{Procedia CIRP}
\runauth{V. Corlay et al.}
\jid{procir}

\usepackage{amssymb}
\usepackage{amsmath}
\usepackage{graphicx}
\usepackage{microtype}
\usepackage{booktabs}
\usepackage{xcolor}
\usepackage{placeins}
\usepackage[subtle,margins=normal,title=tight,
            leadingfraction=0.82,mathdisplays=normal]{savetrees}
\AtBeginDocument{%
  \abovedisplayskip=8pt plus 2pt minus 2pt
  \belowdisplayskip=8pt plus 2pt minus 2pt
  \abovedisplayshortskip=8pt plus 2pt
  \belowdisplayshortskip=8pt plus 2pt minus 2pt
  \setlength{\abovecaptionskip}{4pt}%
  \setlength{\belowcaptionskip}{2pt}%
  \setlength{\textfloatsep}{10pt plus 2pt minus 2pt}%
  \setlength{\dbltextfloatsep}{10pt plus 2pt minus 2pt}%
  \setlength{\intextsep}{8pt plus 2pt minus 2pt}%
  \setlength{\floatsep}{8pt plus 2pt minus 2pt}%
  \setlength{\dblfloatsep}{8pt plus 2pt minus 2pt}%
}
\makeatletter
\renewcommand\section{\@startsection {section}{1}{\z@}%
           {12\p@ \@plus 3\p@ \@minus 2\p@}%
           {8\p@}%
           {\normalsize\bfseries\boldmath}}
\renewcommand\subsection{\@startsection{subsection}{2}{\z@}%
           {8\p@ \@plus 3\p@ \@minus 2\p@}%
           {6\p@}%
           {\normalfont\normalsize\itshape}}
\renewcommand\subsubsection{\@startsection{subsubsection}{3}{\z@}%
           {8\p@ \@plus 3\p@ \@minus 2\p@}%
           {\p@}%
           {\normalfont\normalsize\itshape}}
\makeatother
\usepackage{tikz}
\usetikzlibrary{arrows.meta,positioning,shapes.geometric,calc,fit,backgrounds}

\usepackage[bookmarks=false]{hyperref}
\usepackage{needspace}
\makeatletter
\AtBeginDocument{\immediate\write\@auxout{\string\Newlabel{cor1}{1}}}
\makeatother
\hypersetup{colorlinks,
      linkcolor=black,
      citecolor=black,
      urlcolor=black}

\newcommand{\rv}[2]{#2}
\newcommand{\rvd}[1]{}

\newcommand{\appnote}[1]{}
\newcommand{\appref}[1]{\appnote{\ref{#1}}}
\newcommand{\apprefp}[2]{\appnote{#1~\ref{#2}}}

\begin{document}
\begin{frontmatter}

\dochead{34th CIRP Conference on Life Cycle Engineering (CIRP LCE 2027)}%

\title{A multi-level parametric life-cycle inventory data structure for eco-design space exploration: application to an IGBT power module}

\author[a]{Vincent Corlay\corref{cor1}}
\author[a]{Pierre-Yves Pichon}

\address[a]{Mitsubishi Electric R\&D Centre Europe, Rennes, France}
\aucores{$\ast$\hspace{0.4em}Corresponding author. \textit{E-mail address:} v.corlay@fr.merce.mee.com}

\begin{abstract}
Environmental performance is becoming a design constraint for power
electronics. 
Yet Life Cycle Assessment (LCA) increasingly relies on composite, hierarchical models owned by different actors, and its
``one-shot'' calculations serve regulatory and compliance reporting rather than eco-design. 
This paper
proposes a multi-level parametric life-cycle inventory (LCI) data structure
whose core operation is a multi-level, multi-stakeholder merge:
parametric inventories owned by different value-chain actors are linked into
one connected graph by shared reference flows and parameter couplings.
On the unified super-graph the parametric setup is built once
and a design-of-experiments can be scored as a single vectorized batch, so that
the product can be co-optimized along the value chain. Applied to an
\rv{17}{insulated-gate bipolar transistor (IGBT)} power module cradle-to-gate manufacturing LCI model merged
from \rv{26}{ten plus one} datasets, the approach exposes a cross-level inconsistency that neither owner can see
alone: the die area consumed by the package and the geometry assumed
in the chip maker's impact model can disagree if only the chip functional
unit ($1\,\mathrm{cm}^2$ of good die) is shared, which is current standard practice when, for example, a default ecoinvent dataset is used. Left unresolved, this surfaces as an
impact misestimate or as a module that falls short of its rated current.
Merging the chip and package models links those parameters, and package-level
optimization shows that the environmentally
preferable way to meet a current rating (enlarging dies or paralleling
chips) depends on the semiconductor-level optimum die area.\rvd{40}
\end{abstract}


\end{frontmatter}
\makeatletter
\let\fp@outputdblcol\@outputdblcol
\def\@outputdblcol{\fp@outputdblcol
  \if@firstcolumn\else\global\let\@outputdblcol\fp@outputdblcol
    \insert\@kludgeins{\vskip6mm}\fi}
\makeatother
\enlargethispage{-6mm}


\section{Introduction}
\label{sec:intro}
Environmental performance is becoming a primary design objective for
electronic products, alongside function, cost, reliability, and
regulatory compliance. In the European Union, the Eco-design for Sustainable
Products Regulation (ESPR) and sector-specific measures are progressively turning
life-cycle environmental impact into a design constraint rather than an
after-the-fact report\rv{16}{~\cite{ESPR2024}}. Power electronics, \rv{16}{whose core
technology is the power semiconductor module, is} directly concerned, both because of
the material intensity of its manufacturing and because of its role in the
electrification of energy production and distribution, and mobility\rv{16}{~\cite{Nordelof2019}}.
\rv{16}{Product-specific Life Cycle Assessment (LCA) standards for power electronics are under development, such as
EN~50743 and SEMI Semiconductor Climate Consortium (SCC) initiatives.}

LCA\rvd{16} is the reference methodology to quantify these
impacts across manufacturing, use, and end-of-life, and to expose the hotspots
that drive them~\cite{Guillemet2026}. In practice, however, an LCA study is
increasingly a modeling activity\rvd{13}: inventories are composite,
hierarchical, and only partially validated, and they are assembled from
sub-models owned by different teams or organizations~\cite{Corlay2026}. Their
results are then difficult to reuse and to keep consistent when a design
changes, and the ``one-shot'' calculation of specialist LCA software is poorly
suited to eco-design, which explores a design space with the dimensioning rules
that designers already use.\rvd{40}
Corlay et al.~\cite{Corlay2026} state four requirements for credible
model-based LCA: explicit model \emph{lineage} (R1), clearly defined model
\emph{scope} (R2), end-to-end \emph{traceability} (R3), and managed
\emph{non-obsolescence} (R4).\rvd{40}

\noindent\textbf{Contributions:} This paper proposes a multi-level parametric life-cycle inventory (LCI)
data structure in which independently authored parametric inventories
are linked.\footnote{\rv{8}{The case-study model, its source workbooks, and an
interactive showcase of the merged super-graph are being released as open source
at \url{https://elecimpact-5f903d.frama.io/papers/lce2027-multilevel-lci/}.}}\rvd{40} The contribution has three parts. First, a typed graph representation of parametric
inventories with a reusable formula graph (Section~\ref{sec:structure}). Second, a multi-level, multi-stakeholder merge
that connects inventories owned by different value-chain actors through shared
reference flows and declared cross-level formulas, each dataset remaining a unit
that can be split back (Section~\ref{sec:merge}). Third, a vectorized
design-space exploration that can score a design-of-experiments (DOE) in one batch,
mapping the design parameters $\theta$ to the environmental score $s(\theta)$
(Sections~\ref{sec:dse-batch},~\ref{sec:dse-closed}).\appref{app:vectorized}
The resulting super-graph can be exported and reused by other actors along the
value chain, who then score it against their own background and \rv{17}{life cycle impact assessment (LCIA)} method,
rather than exchanging a single impact figure.
The implementation extends the open-source ElecImpact framework~\cite{ElecImpact}
and the process-based \rv{17}{insulated-gate bipolar transistor (IGBT)} chip model of Guillemet et al.~\cite{Guillemet2026},
and is demonstrated on an IGBT
power module assembled from \rv{26}{ten plus one} parametric
datasets, where unit die area is the optimized design parameter (Section~\ref{sec:case}).\rvd{40}
\rv{1}{The case study shows that die area plays two roles: it sets how much
silicon the package consumes and, in the chip model, the impact of each square
centimetre. Only the merged model captures both, and it shows that whether to
enlarge dies or parallel chips depends on the die area that minimizes the impact
per square centimetre.}

\rv{18}{The paper is organized as follows: Section~\ref{sec:background} reviews
related work, Section~\ref{sec:method} presents the method, Section~\ref{sec:case}
the case study, and Section~\ref{sec:conclusion} the conclusion and limitations.}

\section{Background and related work}
\label{sec:background}
\subsection{Background on parametric and multi-level LCA}
\label{sec:background_parametric_lca}

\rv{14}{Matrix-based LCA efficiently scores a fixed inventory~\cite{Heijungs2002}. The technosphere
and biosphere matrices are solved for a functional unit, and characterization
factors map biosphere flows to indicators such as the EU-driven Product Environmental Footprint indicators
(PEF)~\cite{EF2018}. Open frameworks such as
Brightway~\cite{Mutel2017} expose that calculation as code, so many fixed inventories can be scored from one script.
That calculation represents neither how an inventory depends on design parameters
nor how inventories from different stakeholders connect.} Parametric LCA attaches
parameters to exchange amounts~\cite{Arias2025}. 
Such scalable inventories already
exist in power electronics for an automotive inverter~\cite{Nordelof2019}, IGBT
chip manufacturing~\cite{Guillemet2026}, and a comparison of a silicon IGBT with a
silicon-carbide \rv{17}{(SiC) metal-oxide-semiconductor field-effect transistor (MOSFET)}
module~\cite{Spejo2023}. Symbolic layers such as
\texttt{lca\_algebraic}~\cite{Jolivet2021} make parametric inventories and
sensitivity analysis computationally efficient, but parameters and formulas
remain inside one project and each exchange carries a single expression.\appref{app:closest}

Two lines of work already compose parametric inventories across owners. Appa
LCA~\cite{Peralta2026} composes
foreground datasets whose amounts are formulas and hands over an \emph{impact
model}, one symbolic expression per indicator: the same object as $s(\theta)$
in Eq.~\eqref{eq:stheta}.\appnote{\ref{app:matching}, \ref{app:appa-replay}}
The structure proposed here stays at the inventory level instead, and each
author's dataset remains a unit that can be split back out.\rvd{40} Douziech
et al.~\cite{Douziech2024} combine several parameterized LCIs and bind
parameters per model to avoid name clashes, but composition there
freezes the supplier model to numeric amounts. Instead, this paper
keeps the upstream formulas live across the link. A supplier-side parameter
change still propagates downstream. \rv{2}{Another actor's foreground, once imported, thus
does not become a fixed background but a \emph{middleground}: the actor who uses it can
still edit it and easily use it with their own foreground.}
\rv{19}{To our knowledge, no widely used platform or format lets actors or
researchers share foreground parametric inventories outside private
databases such as ecoinvent. The recent CLIC initiative (Curated Life
cycle Inventory Collection, \url{https://clic.psi.ch/}) does open the
exchange of curated inventories, with review, versioning, and export
to common LCA software, but, to the best of our knowledge, the
host data structures do not support advanced formulas or design
parameters.}
\rv{11}{To the best of our knowledge, managing model-based foreground data in
this way, with an open-source implementation, is novel.}

\subsection{Background on power module design}
\label{sec:background_power_module_design}
\begin{figure}[!ht]
  \centering
  \includegraphics[width=0.6\linewidth]{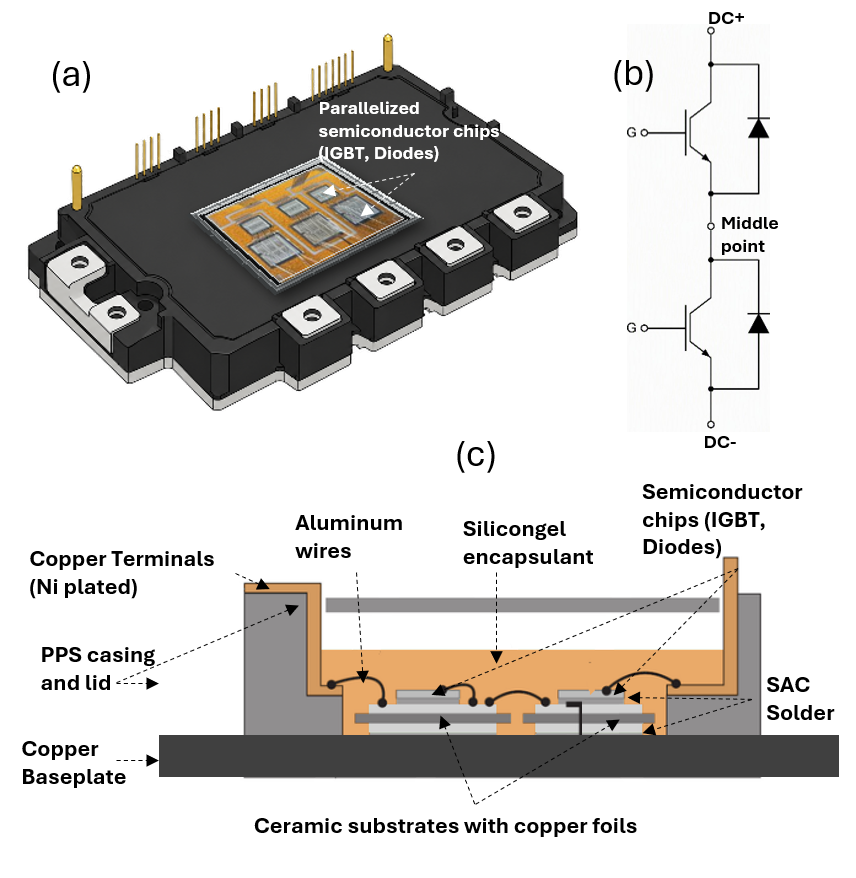}
  \caption{Generic assembly: (a)~external view, (b)~half-bridge, (c)~cross-section.\rvd{40}}
  \label{fig:architecture}
\end{figure}

In a power module\rv{17}{ (PM)}, silicon IGBT or SiC MOSFET dies are soldered to a
heat-dissipating substrate, itself soldered to a metal baseplate, and the
assembly is encapsulated and connected to the converter by terminals
(Fig.~\ref{fig:architecture}(a)). Designing one involves several
actors: the semiconductor manufacturer, raw-material suppliers, sub-component
manufacturers (substrates, connectors, heat sinks), and the module
designer/assembler, each with its own design tools, environmental results, and
bills of materials.\rvd{40} LCIs are currently rarely
exchanged\rv{19}{~\cite{Corlay2026}}, for several reasons: process confidentiality, the lack of standard
frameworks, and the lack of well-defined product-specific rules.

LCA work on this product family already exists and consistently emphasizes the
weight of semiconductor
manufacturing~\cite{Nordelof2019,Baudais2023,Braunwarth2015}.
Guillemet et al.~\cite{Guillemet2026} provide a
process-based parametric LCI of IGBT chip making, expected to be more accurate
than a top-down bill-of-materials inventory.\rvd{40}\appref{app:pm-notes}

Die area is itself a design variable. Several dies are processed on one wafer
and then cut out. \rv{15}{Smaller dies spend a larger share of the wafer on sawing
streets, which are set by the dicing-blade kerf, but they waste less of its edge.}
\rv{20}{Conversely, at a given defect density, smaller dies yield better, since
each is less likely to contain a defect~\cite{Guillemet2026}. Therefore,}
chip-level impact per square centimetre of good die has a minimum as a function
of die area.
\rvd{40}

At module level the main specifications are maximum current rating and
maximum blocking voltage. A prescribed current can be met by enlarging the
dies, by paralleling chips in one package, or by paralleling
packages~\cite{Lesaulnier2026}. The first two levers sit with different
owners (chip area versus chip count), and that two-level trade-off is the case
study of Section~\ref{sec:case}.

\section{A multi-level merge on a parametric LCI graph}
\label{sec:method}
\subsection{A parametric LCI data structure}
\label{sec:structure}
\rvd{40}The data structure, implemented in the open-source
ElecImpact framework~\cite{ElecImpact}, is adapted to eco-design. A project
maps a source onto it through a declared parser specific to the source format.
\rv{5}{A laboratory can declare an extension, e.g., a parser for its
authoring convention, as a Python package built on the generic ElecImpact core.}
Each owner therefore keeps its authoring format. The common target is the
typed LCI graph, with each edge amount bound to a node of the formula graph (see below).

\begin{figure}[t]
  \centering
  \resizebox{0.98\linewidth}{!}{%
  \begin{tikzpicture}[font=\footnotesize,>=Latex,y=0.85cm,
    tn/.style={draw=blue!70!black,text=blue!70!black,rounded corners,fill=white,
      minimum width=1.5cm,minimum height=0.6cm,inner sep=2pt,align=center},
    bio/.style={draw=green!50!black,text=green!40!black,rounded corners,fill=white,
      minimum width=1.3cm,minimum height=0.6cm,inner sep=2pt,align=center},
    proc/.style={draw=black,rounded corners,fill=white,font=\footnotesize\bfseries,
      minimum width=1.5cm,minimum height=0.6cm,inner sep=2pt,align=center},
    par/.style={draw=violet,text=violet!80!black,rounded corners=0.25cm,fill=white,
      minimum width=1.0cm,minimum height=0.55cm,inner sep=2pt,align=center},
    fop/.style={draw=orange!80!black,text=orange!70!black,circle,fill=white,
      minimum size=0.6cm,inner sep=0pt},
    fq/.style={draw=orange!80!black,text=orange!70!black,rounded corners,fill=white,
      minimum width=0.9cm,minimum height=0.55cm,inner sep=2pt},
    lab/.style={fill=white,inner sep=1pt,text=orange!70!black},
    eb/.style={->,blue!70!black,line width=0.7pt},
    ev/.style={->,violet,line width=0.7pt},
    eo/.style={->,orange!80!black,line width=0.7pt}]
    \node[font=\footnotesize\bfseries] at (2.2,4.75) {Typed LCI graph};
    \node[font=\footnotesize\bfseries] at (6.95,4.75) {Formula graph};
    \node[tn] (pa) at (2.2,3.9) {Product A};
    \node[proc] (xa) at (2.2,2.6) {Process A};
    \node[bio] (w) at (0.5,2.6) {water (in)};
    \node[bio] (c) at (3.95,2.6) {CO$_2$ (out)};
    \node[tn] (pc) at (0.75,0.9) {Product C};
    \node[tn] (pb) at (3.65,0.9) {Product B};
    \node[proc] (xb) at (3.65,-0.2) {Process B};
    \draw[eb] (xa) -- node[right=1pt,font=\footnotesize,text=blue!70!black] {produces} (pa);
    \draw[eb] (pb) -- node[lab,pos=0.5] {$q_1$} (xa);
    \draw[eb] (pc) -- node[lab,pos=0.5] {$q_2$} (xa);
    \draw[eb] (xb) -- (pb);
    \draw[->,green!50!black,line width=0.7pt] (w) -- (xa);
    \draw[->,green!50!black,line width=0.7pt] (xa) -- (c);
    \node[par] (m) at (5.55,3.9) {mass};
    \node[par] (a) at (6.95,3.9) {area};
    \node[par] (l) at (8.4,3.9) {loss};
    \node[fop] (x1) at (6.25,2.8) {$\times$};
    \node[fop] (om) at (8.4,2.8) {$1{-}l$};
    \node[fop] (x2) at (7.3,1.55) {$\times$};
    \node[fq] (q1) at (5.55,1.75) {$q_1$};
    \node[fq] (q2) at (7.3,0.3) {$q_2$};
    \draw[ev] (m) -- (x1);
    \draw[ev] (a) -- (x1);
    \draw[ev] (l) -- (om);
    \draw[eo] (x1) -- (q1);
    \draw[eo] (x1) -- (x2);
    \draw[eo] (om) -- (x2);
    \draw[eo] (x2) -- (q2);
    \draw[->,gray,dashed,line width=0.7pt] (q1.west) -- (3.2,1.75);
    \draw[dotted,gray] (4.75,-0.6) -- (4.75,4.5);
    \begin{scope}[font=\scriptsize]
      \draw[blue!70!black,rounded corners=1pt] (0,-1.15) rectangle ++(0.22,0.22);
      \node[anchor=west] at (0.28,-1.04) {technosphere};
      \draw[green!50!black,rounded corners=1pt] (2.15,-1.15) rectangle ++(0.22,0.22);
      \node[anchor=west] at (2.43,-1.04) {biosphere};
      \draw[violet,rounded corners=1pt] (4.0,-1.15) rectangle ++(0.22,0.22);
      \node[anchor=west] at (4.28,-1.04) {input parameters};
      \draw[orange!80!black,rounded corners=1pt] (6.55,-1.15) rectangle ++(0.22,0.22);
      \node[anchor=west] at (6.83,-1.04) {formula nodes};
    \end{scope}
  \end{tikzpicture}}
  \caption{Two complementary views of a parametric inventory. Left: a typed LCI
  graph (a product produced by a process that consumes two other products).
  Right: the formula graph computing the edge amounts $q_1,q_2$ from input
  parameters. \rv{23}{The dashed line links the formula node $q_1$ to the edge whose
  amount it computes, and $q_2$ is read in the same way.} The shared sub-expression
  (namely $\text{mass}\times\text{area}$) is
  stored once and reused rather than duplicated.\rvd{12}}
  \label{fig:graph}
\end{figure}
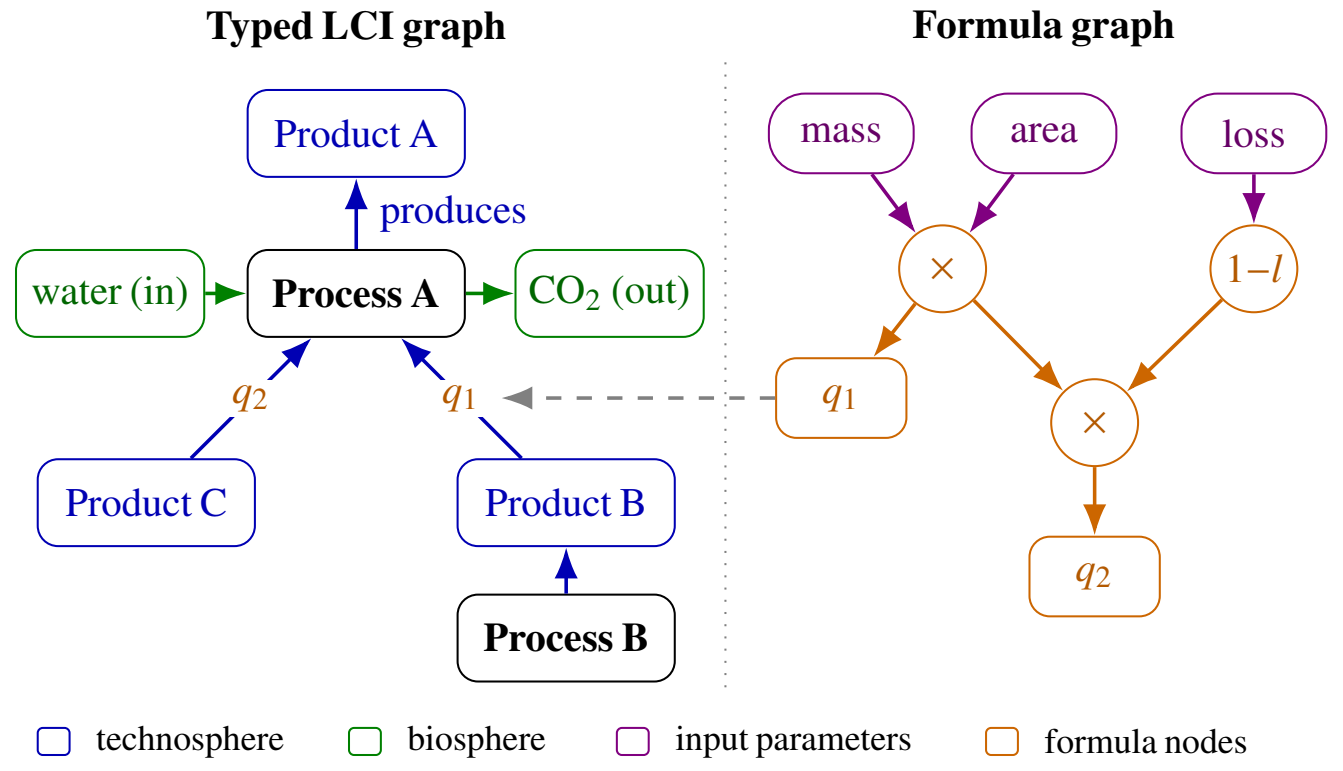

\rv{22}{Fig.~\ref{fig:graph} shows the two views of a parametric inventory.}
An inventory is a directed graph: technosphere nodes (products and services),
processes (including life-cycle stages), biosphere nodes, and
external-dataset references pointing at background databases.
\appref{app:merge} Edges are directed parent$\rightarrow$child
exchanges, each carrying a quantity that may be a numeric value or a
symbolic formula over named parameters. One graph encodes a whole
family of inventories rather than a single one. The foreground is modeled
explicitly while background datasets are referenced as leaves rather
than copied in. Identical background leaves are shared across datasets, whereas
foreground node identities are dataset-scoped, so that same-named parameters
authored by different actors do not collide, unless specified, when datasets are merged.

\label{sec:formula}
A \emph{formula graph} registers each
intermediate expression as its own named node, reused wherever it appears,
\rv{24}{whose formula refers only to the nodes it uses directly, like a spreadsheet
cell} (Fig.~\ref{fig:graph}).
\rv{24}{For example, $p=\text{mass}\times\text{area}$ is stored once, and the edge
amounts substitute that variable: $q_1=p$ and $q_2=p\times(1-\text{loss})$.}
\rv{23}{An edge quantity in the left graph of Fig.~\ref{fig:graph} is the value of a
node of the formula graph on the right.}
This is also how a design model is interfaced: because amounts are
formulas rather than numbers, a source that is itself a dimensioning tool
contributes its engineering rules instead of a frozen result. In the
IGBT dataset used below, the rules that turn die
dimensions into a die count per wafer and a yield stay live.\rvd{40}

Each inventory, referred to as a \emph{dataset} in this paper, owns a
\emph{parameter registry} that holds its named
quantity types: inputs, calculated parameters, reusable
intermediate formula nodes, and fixed constants. \rv{15}{A
\emph{scenario}, one point of a DOE, is a set of input}
values applied on top of that registry at evaluation time, recomputing the
calculated parameters and edge amounts without changing the registry or
the formula text. A DOE is therefore reproducible.

\begin{figure*}[t!]
  \centering
  \resizebox{0.88\textwidth}{!}{%
  \begin{tikzpicture}[font=\scriptsize,>=Latex,y=0.9cm,
    ds/.style={draw,rounded corners,fill=blue!8,align=center,inner sep=1.6pt,minimum height=5mm},
    pin/.style={draw,rounded corners,fill=yellow!30,align=center,inner sep=1.1pt,font=\scriptsize},
    pcalc/.style={draw,rounded corners,fill=orange!25,align=center,inner sep=1.2pt,font=\scriptsize},
    qlab/.style={fill=white,text=orange!85!black,align=center,inner sep=0.8pt,font=\scriptsize},
    ed/.style={->,blue!80!cyan,line width=0.6pt},
    edq/.style={->,orange!85!black,line width=0.6pt},
    own/.style={->,black,densely dashed,line width=0.6pt}]
    \node at (-3.55,3.38) {materials};
    \node at (0.45,3.38) {semi-finished products and chips};
    \node at (4.55,3.38) {PM manufacturer};
    \node[ds,minimum width=2.45cm] (bmet) at (-3.55,2.50) {metal sourcing};
    \node[ds,minimum width=2.45cm] (bni) at (-3.55,1.45) {Ni plating};
    \node[ds,minimum width=2.85cm] (bsub) at (0.45,2.50) {substrate model (DCB)};
    \node[ds,minimum width=2.85cm] (bims) at (0.45,1.80) {IMS substrate};
    \node[ds,minimum width=2.85cm] (bbase) at (0.45,1.10) {baseplate};
    \node[ds,minimum width=2.85cm] (bag) at (0.45,0.40) {Ag paste};
    \node[ds,minimum width=2.85cm] (bigbt) at (0.45,-0.30) {IGBT};
    \node[ds,minimum width=2.85cm] (bdio) at (0.45,-1.00) {diode};
    \node[ds,minimum width=2.55cm] (bspt) at (4.55,2.50) {PM sub-parts};
    \node[ds,minimum width=2.55cm] (basp) at (4.55,1.80) {PM assembly process};
    \node[ds,minimum width=2.55cm,minimum height=1.45cm] (bpmd) at (4.55,0.45)
      {PM Designer\\(power module)};
    \node[pin] (bxyI) at (-1.85,-0.30) {$X_\mathrm{I},Y_\mathrm{I}$};
    \node[pin] (bxyD) at (-1.85,-1.00) {$X_\mathrm{D},Y_\mathrm{D}$};
    \node[pin] (bN) at (6.75,0.45) {$N_\mathrm{I},N_\mathrm{D}$};
    \draw[own] (bxyI) -- (bigbt);
    \draw[own] (bxyD) -- (bdio);
    \draw[own] (bN) -- (bpmd);
    \draw[ed] (bmet) -- (bni);
    \draw[ed] (bmet.east) -- (bsub.west);
    \draw[ed] (bmet.east) -- (bims.west);
    \draw[ed] (bmet.east) -- (bbase.west);
    \draw[ed] (bmet.east) -- (bag.west);
    \draw[ed] (bni.east) -- (bims.west);
    \draw[ed] ([xshift=8mm]bmet.north) -- (-2.75,3.05) -- (4.55,3.05) -- (bspt.north);
    \draw[ed] (bsub.east) -- ([yshift=6.5mm]bpmd.west);
    \draw[ed] (bims.east) -- ([yshift=4.5mm]bpmd.west);
    \draw[ed] (bbase.east) -- ([yshift=2.5mm]bpmd.west);
    \draw[ed] (bag.east) -- ([yshift=0.5mm]bpmd.west);
    \draw[ed] (basp) -- (bpmd);
    \node[pcalc] (baI) at (3.95,-0.95) {$A_\mathrm{I}{=}X_\mathrm{I}Y_\mathrm{I}$};
    \node[pcalc] (baD) at (5.20,-0.95) {$A_\mathrm{D}{=}X_\mathrm{D}Y_\mathrm{D}$};
    \draw[edq] (bxyI.west) -- (-2.60,-0.30) -- (-2.60,-1.55) -- (3.95,-1.55)
      -- (baI.south);
    \draw[edq] (bxyD.west) -- (-2.85,-1.00) -- (-2.85,-1.75) -- (5.20,-1.75)
      -- (baD.south);
    \draw[own] (baI.north) -- ([xshift=-6mm]bpmd.south);
    \draw[own] (baD.north) -- ([xshift=6mm]bpmd.south);
    \draw[edq] (bspt.east) -- (6.10,2.50) |- node[qlab,pos=0.3] {$\propto A_\mathrm{total}$}
      ([yshift=4mm]bpmd.east);
    \draw[edq] (bigbt.east) -- node[qlab,pos=0.55] {$\propto N_\mathrm{I}A_\mathrm{I}$}
      ([yshift=-2.5mm]bpmd.west);
    \draw[edq] (bdio.east) -- node[qlab,pos=0.55] {$\propto N_\mathrm{D}A_\mathrm{D}$}
      ([yshift=-5.5mm]bpmd.west);
    \node[text=gray!60!black] at (0.45,-2.10)
      {one box = one dataset;
       $A_\mathrm{total}=N_\mathrm{I}A_\mathrm{I}+N_\mathrm{D}A_\mathrm{D}$};
    \begin{scope}[on background layer]
      \node[draw,dashed,rounded corners,fill=green!3,inner sep=4pt,
            fit=(bmet)(bni)] {};
      \node[draw,dashed,rounded corners,fill=green!3,inner sep=4pt,
            fit=(bsub)(bdio)] {};
      \node[draw,dashed,rounded corners,fill=blue!3,inner sep=4pt,
            fit=(bspt)(bpmd)] {};
    \end{scope}

    \node[ds,minimum height=2.4mm,minimum width=4mm,inner sep=1pt] (l1)
      at (-6.2,-2.75) {};
    \node[right=0.6mm of l1] {dataset};
    \node[pin,minimum height=2.4mm,minimum width=4mm,inner sep=1pt] (l2)
      at (-4.30,-2.75) {};
    \node[right=0.6mm of l2] {formula-graph input};
    \draw[ed] (-1.30,-2.75) -- (-0.70,-2.75);
    \node[right] at (-0.65,-2.75) {blue: constant supply};
    \draw[edq] (1.75,-2.75) -- (2.35,-2.75);
    \node[right] at (2.40,-2.75) {orange: binding / scaled supply};
    \draw[own] (5.95,-2.75) -- (6.55,-2.75);
    \node[right] at (6.60,-2.75) {black dashed: dataset input};
  \end{tikzpicture}}
  \caption{\rv{27}{The ten plus one datasets after the merge (PM: power module\rv{17}{; DCB: direct copper bonded; IMS: insulated metal substrate}).} Each box is a \emph{dataset}
  (typed LCI graph + formula graph, Fig.~\ref{fig:graph}). Yellow pins:
  formula-graph inputs. \rv{25}{Black dashed:} dataset input parameters before binding.
  Orange: area bindings and \rv{25}{supplies scaled by the areas}. Blue:
  supply flows, constant in this DOE. \rv{25}{Green background: materials and
  semi-finished products, including the chips. Blue background: module
  manufacturer.}\rvd{12}\rvd{21}}
  \label{fig:supergraph}
\end{figure*}
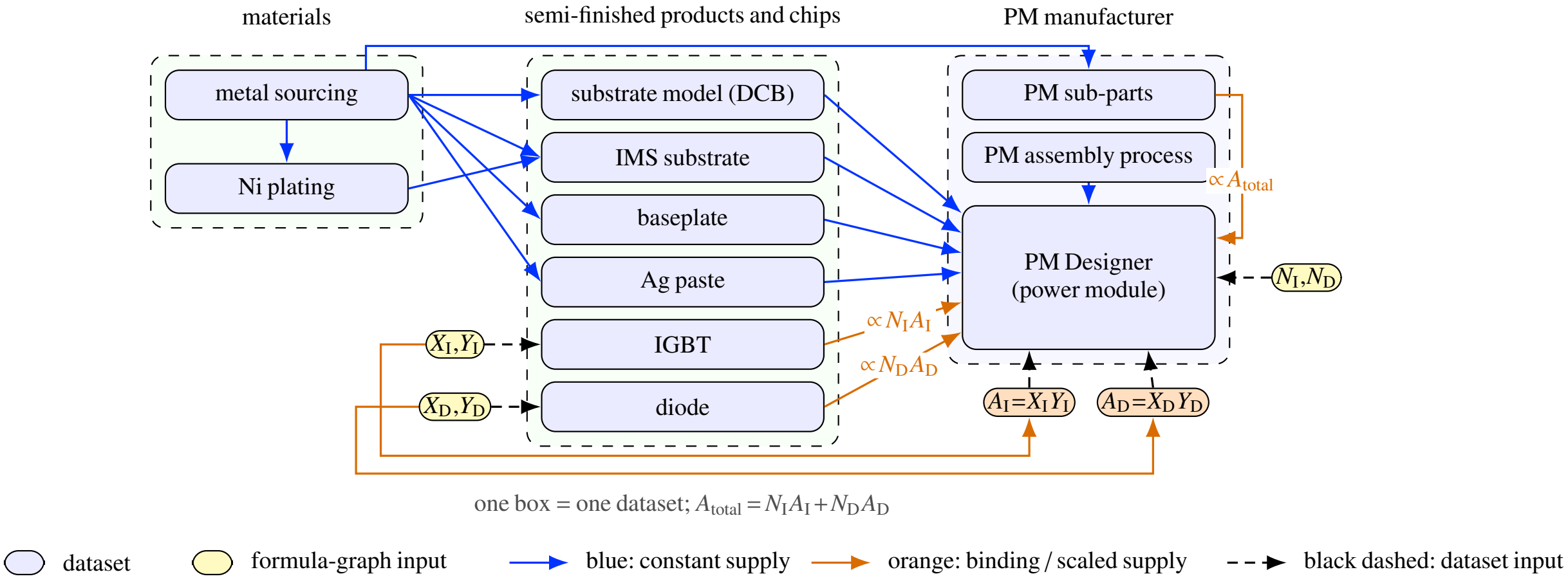

\subsection{Multi-level, multi-stakeholder integration}
\label{sec:merge}
Real value chains are modeled by the different actors of
Section~\ref{sec:background_power_module_design}.\rvd{40} Each imported source becomes
one dataset: the unit of ownership, of the parameter registry, and of the
merge. A bill-of-material reference to a product produced in another
dataset is kept at import as an unresolved external pointer, and connecting
those pointers is what turns a set of independent datasets into one connected system.
The merged graph can be split back into per-owner datasets
(Fig.~\ref{fig:supergraph}). Integration links and references data
rather than copying it into one actor's file.

In the case study, \rv{26}{ten} workbooks are parsed \rv{26}{and mapped to the
ElecImpact data structure as} datasets, loaded into
one graph, and merged into a connected \emph{super-graph}.\apprefp{Fig.}{fig:mergeflow} 
\rv{26}{The workbooks are Brightway-compatible Excel files holding the
inventories and their (unmerged) parametrized models: IGBT chip, diode chip, metal sourcing, Ni plating,
Ag paste, baseplate, DCB substrate model, IMS substrate, PM sub-parts, and PM
assembly process. An eleventh dataset, the PM Designer, holds the power module
and $N_{\mathrm{I}}$, $N_{\mathrm{D}}$ (Fig.~\ref{fig:supergraph}).}
They are coupled through shared \emph{reference flows} on the LCI graph and
through declared couplings of formula-graph parameters
(Fig.~\ref{fig:supergraph}). Where the module assembly consumes a chip product,
the edge is redirected onto the supplier's process (demand in cm$^2$ of
silicon, not a chip count). A parameter change on the supplier side
then propagates downstream. 

Merging also flattens every dataset's parameter registry into a single table.
Colliding parameter names are namespaced by their dataset, unless a parameter is
explicitly declared shared
(Section~\ref{sec:structure}). This is the mechanism that lets one DOE
address parameters that live at different architectural levels at once,
for instance the module-level chip counts $N_{\mathrm{I}}$ and $N_{\mathrm{D}}$
together with the semiconductor-level die dimensions
$X_{\mathrm{I}},Y_{\mathrm{I}}$ and $X_{\mathrm{D}},Y_{\mathrm{D}}$.

Namespacing only places those parameters side by side.
A declared coupling, or \emph{binding}, then computes one dataset's
parameter from another's. In the case study, two bindings do this:
the \rv{26}{PM Designer's} single-chip areas are $A_\mathrm{I}=X_\mathrm{I}Y_\mathrm{I}$ and
$A_\mathrm{D}=X_\mathrm{D}Y_\mathrm{D}$ (with unit conversion), each
reading die sizes from its own semiconductor dataset. Each coupling turns the
target into a calculated parameter of the unified table.
Since a chip product is bought in square centimetres of
good die, those areas enter the consumed amounts
directly: the module demands
$\propto N_{\mathrm{I}}A_{\mathrm{I}}$ of the IGBT
product, $\propto N_{\mathrm{D}}A_{\mathrm{D}}$ of the diode product, and the
die solder mass
$m_{\mathrm{solder}}\propto N_{\mathrm{I}}A_{\mathrm{I}}+N_{\mathrm{D}}A_{\mathrm{D}}$.
This is what makes the coupling cross-level: one die size acts twice, at two
levels. It sets how many square centimetres the module consumes, and,
inside the chip dataset that owns it, how much one square centimetre
costs, through the die count per wafer and the yield. Neither chip dataset's
unit inventory is rewritten, yet a single DOE moves demand
and intensity together, which a single-level parameterization cannot express.\rvd{40}

\Needspace{6\baselineskip}
\subsection{Design-space exploration and scoring}
\label{sec:dse}
A design space can then be scored in two complementary ways.
One way evaluates the design-of-experiments as a single vectorized batch.
The other reads the same operators in closed form, as a map of the design
parameters.

\subsubsection{Vectorized batch}
\label{sec:dse-batch}
Topology, the unified parameter table (couplings included),
and the exchange formulas do not depend on the swept values. They are
assembled once. A DOE is a batch of input overlays.\apprefp{Fig.}{fig:mergeflow}
The merged foreground is matched against the ecoinvent~3.9.1 cutoff
background~\cite{Wernet2016} and scored with the \rv{17}{Environmental Footprint (EF)}~v3.1 method (16
indicators)~\cite{EF2018}. We report climate change, measured as \rv{17}{global warming potential (GWP100)}, as the headline
indicator. \rv{8}{The scores of all 16 indicators will be provided with the model.}
Two speed-ups follow. First, calculated parameters and exchange amounts are
evaluated in one dependency-ordered, element-wise pass over the whole
batch.\rvd{40} Second, the background is likewise scenario-independent: it is
factorized once into a per-unit characterized operator. Each scenario
reduces to a small foreground solve and a lookup, and the whole DOE collapses
to one dense matrix product on CPU vector units or a GPU, orders of magnitude
faster than re-running a spreadsheet per scenario\rv{7}{, since each further
scenario only adds one column to its demand matrix}.\apprefp{Appendix}{app:vectorized-batch}

\subsubsection{Closed-form analytical scoring}
\label{sec:dse-closed}
The same once-built operators admit a closed-form reading, as an alternative
to enumerating that DOE, and, unlike the impact model of~\cite{Peralta2026}, it
spans several owners' graphs at the inventory level.\rvd{40}
Let $\theta$ be the vector of design parameters from the unified registry,
and let $s(\theta)\in\mathbb{R}^{16}$ be the EF score vector. For instance,
$s_{\mathrm{GWP}}(\theta)$ denotes its climate-change (GWP) component. 
Because the once-built operators $H$ (per-unit
characterized background) and $G=C B_f$ (characterized foreground
emissions) do not depend on $\theta$, the score is the map
\begin{equation}\label{eq:stheta}
  s(\theta) \;=\; H\,d_{\mathrm{ref}}(\theta) \;+\; G\,x_f(\theta),
\end{equation}
where $d_{\mathrm{ref}}(\theta)$ is the demand of referenced background
products, $x_f(\theta)$ the foreground activity levels, $C$ the
characterization matrix and $B_f$ the foreground emissions.
Because the merged foreground is a \rv{28}{directed acyclic graph (DAG), that is, no
chain of exchanges returns to its start,} the score is a sum over supply paths of
products of exchange amounts. That expression is polynomial in the amounts,
and rational if a formula puts a design parameter in a denominator. It is
not a symbolic inversion of
ecoinvent.\apprefp{Appendix}{app:vectorized-closed}\rvd{40} The same
map, differentiated, gives design-parameter trends as exact derivatives
rather than sampled slopes.

\section{Case study and results: an IGBT power module design tool}
\label{sec:case}
\rv{3}{The scores below are obtained in five steps. The ten workbooks are parsed
into datasets, which are merged with the PM Designer through their reference flows
(Section~\ref{sec:merge}). The area bindings
$A_{\mathrm{I}}=X_{\mathrm{I}}Y_{\mathrm{I}}$ and
$A_{\mathrm{D}}=X_{\mathrm{D}}Y_{\mathrm{D}}$ are declared, the iso-rating
equalities of Eq.~\eqref{eq:rating-rho} fix the total silicon of each chip family
(Section~\ref{sec:results}), and $s(\theta)$ is evaluated on the super-graph
(Section~\ref{sec:dse}).}

\subsection{Device and default configuration}
\rv{29}{The goal is to explore, for eco-design, how chip area and chip count
should be split to meet a current rating on a typical assembly.}\rvd{40}
The package is held constant (Fig.~\ref{fig:architecture}(c)). Only die area
and chip count vary in the eco-design study.
The chips form a half-bridge of two IGBT switches and their antiparallel diodes
(Fig.~\ref{fig:architecture}(b)).\rvd{40}\appref{app:coarse} The default
device under test (DUT) is that half-bridge.\rvd{30}
\rv{30}{The default parameters are the 1200~V blocking voltage,
$N_{\mathrm{I}}=N_{\mathrm{D}}=6$, the die areas of case~A in
Table~\ref{tab:scenarios}, and the current densities of Section~\ref{sec:results}.}
\rvd{40}\appnote{\ref{app:merge}, \ref{app:coarse}}
\rv{4}{The merged graph holds about 700 LCI nodes, 1100 exchanges, 1100
parameters, and 1100 formula nodes, each stored once and referenced.}
The functional unit is \rv{29}{one 1200~V half-bridge power module at a
specified current rating}. The rating is left a parameter because the preferred
design (chip area) changes as a function of the rating
(Section~\ref{sec:results-rating}). The design study of
Section~\ref{sec:results} scores one IGBT switch and its diode, and reports
results per switch.
\rv{29}{The system boundary is cradle-to-gate manufacturing, with the background
and impact method of Section~\ref{sec:dse-batch}.}

As in Section~\ref{sec:merge}, die area appears in two roles. At the
package level $N_{\mathrm{I}}A_{\mathrm{I}}$ is a
\emph{quantity}: the square centimetres of good die the module consumes from the
chip dataset, which Eq.~\eqref{eq:rating-rho} turns into a rating. At the
semiconductor level $A_{\mathrm{I}}$ is a \emph{model parameter}: it sets how
many good dies a wafer yields, and hence the impact of one square centimetre. A
module can therefore hold exactly the right silicon and still have it priced at
the wrong die size.\rvd{40}
Table~\ref{tab:scenarios} records four footprints of that default. A and B consume
the right silicon (a consistent $600$~A) but price each square centimetre
off the wrong die. D aligns the two on the chip side without re-imposing the
rating. The quantity then moves and the part is no longer the specified
half-bridge. Only C is consistent on both counts. Neither owner can see the gap
alone.\appref{app:example}
\rv{31}{The scores of A, B, C, and D are $44.33$, $50.38$, $44.79$, and
$38.29$~kg~CO$_2$-eq: B lies $12.5\%$ above C, and A and D lie $1.0\%$ and
$14.5\%$ below it.}

\begin{table*}[t]
  \centering
  \caption{Four footprints of the same nominal part. Consumed $A$ is the
  package quantity (power-module level). Pricing $A$ is the chip-level model
  parameter that sets the impact of each cm$^2$.\rvd{40}
  $\Delta$ is relative to C. \rv{34}{In D, the rating differs by chip type
  (one switch, three chips of each type): $480$~A for the IGBTs and $384$~A for
  the diodes.}}
  \label{tab:scenarios}
  \footnotesize
  \begin{tabular}{@{}lccccrr@{}}
    \toprule
    & Consumed $A_{\mathrm{I}}/A_{\mathrm{D}}$
      & Pricing $A_{\mathrm{I}}/A_{\mathrm{D}}$
      & $A_{\mathrm{total}}$
      & Rating
      & $s_{\mathrm{GWP}}$
      & $\Delta$ \\
    & (mm$^2$) & (mm$^2$) & (cm$^2$) & (A) & \rv{32}{(kg CO$_2$-eq)} & (\%) \\
    \midrule
    A: default, uncoupled
      & $125/80$
      & \rv{34}{$100/51.2$}
      & $12.30$
      & $600$
      & $44.33$
      & $-1.0$ \\
    B: default, larger mismatch
      & $125/80$
      & $375/240$
      & $12.30$
      & $600$
      & $50.38$
      & $+12.5$ \\
    C: consistent, iso-rated
      & $125/80$
      & $125/80$
      & $12.30$
      & $600$
      & $44.79$
      & -- \\
    D: aligned by hand, rating unchecked
      & \rv{34}{$100/51.2$}
      & \rv{34}{$100/51.2$}
      & $9.07$
      & \rv{34}{$480$ (IGBT), $384$ (diode)}
      & $38.29$
      & $-14.5$ \\
    \bottomrule
  \end{tabular}
\end{table*}

\begin{figure*}[t]
  \centering
  \includegraphics[width=\textwidth,height=0.14\textheight,keepaspectratio]{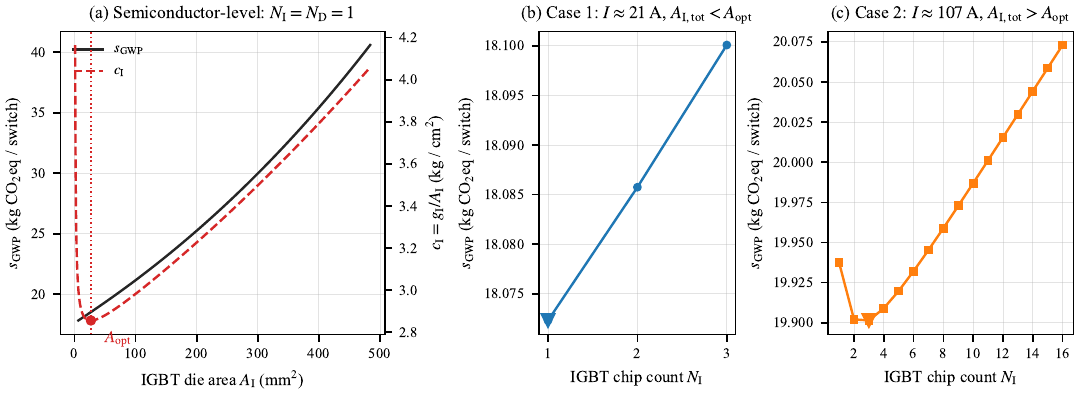}
  \caption{Two-rating experiment. (a)~At $N_{\mathrm{I}}=1$, switch
  GWP (solid) rises with silicon while $c_{\mathrm{I}}$ (dashed) has a
  minimum at $A_{\mathrm{opt}}$. (b),~(c)~$s_{\mathrm{GWP}}(N_{\mathrm{I}})$
  on either side of $A_{\mathrm{opt}}$.\rvd{40}}
  \label{fig:ppc-rating}
\end{figure*}

\subsection{Eco-design under iso-rating}
\label{sec:results}
\subsubsection{Parameters and the iso-rating restriction}
\rv{37}{Typical current densities for 1200~V devices, used as a linear proxy from die
area to current, are derived from datasheets~\cite{STMicroelectronics2026}:}
$\rho_{\mathrm{I}}=1.6\,\mathrm{A/mm}^2$ (IGBT) and
$\rho_{\mathrm{D}}=2.5\,\mathrm{A/mm}^2$ (diode). For the scored connection
(one switch and its free-wheeling diode),
\begin{equation}
  N_{\mathrm{I}} A_{\mathrm{I}}
  = I_{\mathrm{rating}}/\rho_{\mathrm{I}},
  \qquad
  N_{\mathrm{D}} A_{\mathrm{D}}
  = I_{\mathrm{rating}}/\rho_{\mathrm{D}},
  \label{eq:rating-rho}
\end{equation}
where $I_{\mathrm{rating}}$ is the current of that one switch and
$A_{\mathrm{I}}$, $A_{\mathrm{D}}$ the single-chip areas.
\rv{36}{From here on, $N_{\mathrm{I}}$ and $N_{\mathrm{D}}$ count the chips of
that one switch: three of each type at $600$~A by default, the default module
having two switches (hence six chips of each type).}
With $\rho$ held constant, any chosen rating pins
$N_{\mathrm{I}}A_{\mathrm{I}}$ and $N_{\mathrm{D}}A_{\mathrm{D}}$
separately, so each scored module carries a diode able to pass its own rating.
Section~\ref{sec:results-rating} scores two such ratings.\rvd{40}
\rv{33}{In Table~\ref{tab:scenarios}, case~C, consistent at $600$~A, holds
$A_{\mathrm{total}}=12.30\,\mathrm{cm}^2$ of
chip area in the module, whereas the $9.07\,\mathrm{cm}^2$ of case~D comes from areas aligned by hand
without restoring the rating.}\appref{app:pm-notes}

With $\theta=(A_{\mathrm{I}},A_{\mathrm{D}},N_{\mathrm{I}},N_{\mathrm{D}})$ the
parameters exposed through the merge (Section~\ref{sec:merge},
Fig.~\ref{fig:supergraph}) and varied in this study, the eco-design problem
is\rvd{40}
\begin{equation}
  \min_{\theta}\; s_{\mathrm{GWP}}(\theta)
  \quad\text{s.t.}\quad
  N_{\mathrm{I}}A_{\mathrm{I}} = \frac{I_0}{\rho_{\mathrm{I}}},
  \qquad
  N_{\mathrm{D}}A_{\mathrm{D}} = \frac{I_0}{\rho_{\mathrm{D}}},
  \label{eq:opt-body}
\end{equation}
with $I_0$ the prescribed rating of one switch,
$N_{\mathrm{I}},N_{\mathrm{D}}$ integer and
each die area within the sizes the substrate can host\rvd{36}.

The two equalities, one per chip family rather than one aggregate rating, define
the iso-rating restriction.\rvd{40} No electro-thermal model is used. Current
capability simply scales with chip area at the constant densities above.
The two integer counts then fix the die areas.

Under an integer relaxation of die-per-wafer rounding, the closed form of
Eq.~\eqref{eq:stheta} makes the two chip-family contributions separable
($\partial^2 s/\partial N_{\mathrm{I}}\partial N_{\mathrm{D}}=0$):
\begin{equation}\label{eq:perchip}
  s(\theta) = s_{\mathrm{pkg}}
    + N_{\mathrm{I}}\,g_{\mathrm{I}}(A_{\mathrm{I}})
    + N_{\mathrm{D}}\,g_{\mathrm{D}}(A_{\mathrm{D}}),
\end{equation}
where \rv{35}{$s_{\mathrm{pkg}}$ is the package contribution (substrate, baseplate,
frame, and the assembly steps that stay fixed), which does not depend on the chip
counts, and} $g_{\mathrm{I}}$ and $g_{\mathrm{D}}$ are the impact of one IGBT and one
diode die, each read through its area alone. A die's impact is all area-scaled,
so
\begin{equation}\label{eq:percm2}
  g(A) = A\,c(A),
\end{equation}
which defines $c(A)$, the impact per square centimetre. Because the iso-rating
constraint $NA=I_0/\rho$ of Eq.~\eqref{eq:opt-body} fixes each family's total
area, optimization reduces to choosing the integer count that puts the die
area closest to the minimum of $c(A)$, subject to geometric bounds.
The minimization over the super-graph does not require this reading.\rvd{40}

\subsubsection{Two ratings around the semiconductor-level optimum}
\label{sec:results-rating}
\rvd{36}For the optimization we take
$N_{\mathrm{D}}=1$ and resize $A_{\mathrm{D}}$ to the rating.
Only the IGBT split $N_{\mathrm{I}}$ stays free, the diode entering each
curve as a per-rating constant that shifts it without moving its minimum.
The plotted $s_{\mathrm{GWP}}$ (Fig.~\ref{fig:ppc-rating}) remains a full switch
score, package and diode included, not a chip-only inventory.\rvd{40}

\paragraph{Semiconductor-level sweep}
Square IGBT dies are swept from $2$ to $22$~mm on a side at
$N_{\mathrm{I}}=N_{\mathrm{D}}=1$, the diode following the rating each die
stands for (Fig.~\ref{fig:ppc-rating}(a)). Switch GWP rises monotonically
across the sweep, from $17.83$ to $40.60$~kg~CO$_2$-eq: adding silicon always
costs more.\rvd{40} What sets
the package-level iso-rating split instead is the IGBT impact per square centimetre
$c_{\mathrm{I}}=g_{\mathrm{I}}/A_{\mathrm{I}}$ of Eq.~\eqref{eq:percm2}: the
wafer-utilization curve of
Section~\ref{sec:background_power_module_design}, a property of the IGBT
dataset that does not move with the diode. Its interior minimum, the root of
$\mathrm dc_{\mathrm{I}}/\mathrm dA=0$ on the closed form, is
$A_{\mathrm{opt}}=26.77\,\mathrm{mm}^2$ ($5.17$~mm square), with
$c_{\mathrm{I}}=2.856$~kg~CO$_2$-eq/cm$^2$,\rvd{40}
where the local exponent of $g_{\mathrm{I}}\propto A^{p}$ crosses one: $p=1$ at
$A_{\mathrm{opt}}$ and $p>1$ for every larger die.\appref{app:isoarea}

\paragraph{Package-level sweep with two current ratings}
Two ratings are scored, both chip types sized by
Eq.~\eqref{eq:rating-rho}: case~1 at $\approx 21$~A and case~2 at
$\approx 107$~A. Dies outside $2$--$22$~mm on a side
are dropped, and that box alone sets how far a family can be split
(Fig.~\ref{fig:ppc-rating}(b),~(c)).\appref{app:pm-notes}
Case~1 puts the IGBT silicon below $A_{\mathrm{opt}}$ and $s_{\mathrm{GWP}}$ is
lowest at the single chip.
Case~2 puts it above $A_{\mathrm{opt}}$ and $s_{\mathrm{GWP}}$ is lowest at
$N_{\mathrm{I}}=3$, the count that puts the per-die area closest to
$A_{\mathrm{opt}}$,
while a single $66.9$~mm$^2$ die and the finest split are each worse. 

Paralleling helps only when it moves die area toward\rvd{13}
$A_{\mathrm{opt}}$. Optimized packages therefore prefer ratings that are integer
multiples of \rv{15}{$A_{\mathrm{opt}}\rho_{\mathrm{I}}\approx 43$~A per IGBT switch}. 
Note that $c_{\mathrm{I}}$ does not change rapidly near its minimum, so the
exact $N_{\mathrm{I}}$ is not critical: in case~2 the gain against $N=1$ is
only $0.18\%$ at $107$~A.\appnote{\ref{app:pm-notes}, \ref{app:isoarea}}

\subsection{Reading the results across levels}
\label{sec:discussion}
The merged model yields two cross-level readings.\rvd{40} First, coupling the package and chip parameters
exposes \rv{38}{a $13.6\%$ difference in $s_{\mathrm{GWP}}$ between the uncoupled
default A and the area-aligned case~D ($-14.5\%$ relative to C in
Table~\ref{tab:scenarios})}: an impact misestimate, a hidden shortfall
against the rated current, or both, because the die area consumed by the package
and the geometry assumed in the chip owner's impact model disagreed. Such inconsistencies
arise because classical LCA scales linearly with the defined functional unit,
typically a die area, dropping the non-linear effect of die size that lives in
the models embedded in the inventories.\rvd{40} Second, under the
iso-rating constraint the module-level chip count should move individual die
areas toward the semiconductor-level minimum of impact per unit area.\rvd{40} Both readings need simultaneous access to
package demand and semiconductor manufacturing dependencies, which neither
stakeholder model holds alone.\appref{app:example}
\rv{39}{The limitations of this study are listed in Section~\ref{sec:conclusion}.}

\section{Conclusion and future work}
\label{sec:conclusion}
We presented a multi-level parametric LCI data structure whose workflow merges
datasets owned by different value-chain actors into one graph, couples their
parameters by declared formulas, and scores a design-of-experiments as one
vectorized batch.\rvd{40} Applied to an IGBT power-module
design tool, the approach identifies the environmentally preferable split
between chip area and the number of parallel chips along a constant-rating
line, which depends on the rating relative to
$A_{\mathrm{opt}}$ (Section~\ref{sec:results-rating}).\rvd{40} The structure
also goes toward the requirements R1--R4
of~\cite{Corlay2026} by keeping
lineage, scope, and formulas explicit and by sharing a versioned model rather
than a single score.\rvd{40}

Several limitations set up future work. The \rv{26}{ten plus one} datasets were merged inside
one project, so the access control and contractual data sharing of an exchange
between separate companies are not exercised.
The electricity mix is held fixed (\rv{17}{ecoinvent global and rest-of-world datasets, GLO/RoW}), even though it is known to be
significant~\cite{Guillemet2026}. Topology choices (e.g., with or without baseplate) and proxy selection are not yet exposed as
explicit variables.\rvd{40}
Finally, rating is imposed through constant current densities, which an
electro-thermal model would refine.\rvd{40} \rv{6}{The structure is
being tested on parametric data from other laboratories, such as naKnow
(\href{https://naknow.eco/}{naknow.eco}) and ECS-LCA
(\href{https://github.com/Sufficient-ECS/ECS-LCA}{github.com/Sufficient-ECS/ECS-LCA}).}
Future work will extend the approach to system and system-of-systems design.\rvd{40}




\begin{thebibliography}{00}

\bibitem[EU(2024)]{ESPR2024}European Parliament and Council of the European Union, 2024. Regulation (EU) 2024/1781 establishing a framework for the setting of ecodesign requirements for sustainable products. OJ L 2024/1781.\rvd{9}

\bibitem[Nordel\"of et al.(2019)]{Nordelof2019}Nordel\"of, A., Alatalo, M., Ljunggren S\"oderman, M., 2019. A scalable life cycle inventory of an automotive power electronic inverter unit---part I: design and composition. Int. J. Life Cycle Assess. 24, 78--92.

\bibitem[Guillemet et al.(2026)]{Guillemet2026}Guillemet, T., Pichon, P.-Y., Degrenne, N., 2026. An Open-Source Life Cycle Inventory (LCI) Model to Assess the Environmental Impacts of IGBT Power Semiconductor Manufacturing. Sustainability 18, 2663.

\bibitem[Corlay et al.(2026)]{Corlay2026}Corlay, V., Bekri, D., Lacroix, M.-A., et al., 2026. All LCA models are wrong. Are some of them useful? Towards open computational LCA in ICT. In: Proc. CF '26 Companion. ACM, 18--29.\rvd{10}

\bibitem[GDR DEFIE(2026)]{ElecImpact}GDR DEFIE, 2026. ElecImpact: an open platform for parametric LCI data. \rv{10}{\url{https://framagit.org/defie/elecimpact}}

\bibitem[Heijungs and Suh(2002)]{Heijungs2002}Heijungs, R., Suh, S., 2002. The Computational Structure of Life Cycle Assessment. Springer, Dordrecht.

\bibitem[EC(2021)]{EF2018}European Commission, 2021. Recommendation (EU) 2021/2279 on the use of the Environmental Footprint methods (PEF/OEF), incl. EF~v3.1 characterisation factors.

\bibitem[Mutel(2017)]{Mutel2017}Mutel, C., 2017. Brightway: An open source framework for Life Cycle Assessment. J. Open Source Softw. 2 (12), 236.

\bibitem[Arias et al.(2025)]{Arias2025}Arias, A., Moreira, M.T., Heijungs, R., et al., 2025. Advancing parametric life cycle assessment (pa-LCA): A systematic review and methodological roadmap for enhanced sustainability assessments. Sustain. Prod. Consum. 61, 231--246.

\bibitem[Spejo et al.(2023)]{Spejo2023}Spejo, L.B., Akor, I., Rahimo, M., et al., 2023. Life-cycle energy demand comparison of medium voltage Silicon IGBT and Silicon Carbide MOSFET power semiconductor modules in railway traction applications. Power Electron. Devices Compon. 6, 100050.

\bibitem[Jolivet et al.(2021)]{Jolivet2021}Jolivet, R., Clavreul, J., Bri\`ere, R., et al., 2021. lca\_algebraic: a library bringing symbolic calculus to LCA for comprehensive sensitivity analysis. Int. J. Life Cycle Assess. 26, 2457--2471.

\bibitem[P\'eralta et al.(2026)]{Peralta2026}P\'eralta, M., Torcaso, M., Gu\'erid, J., et al., 2026. Appa LCA: a framework to ease the integration of Life Cycle Assessment into design flows. Clean. Environ. Syst. 22, 100490.\rvd{10}

\bibitem[Douziech et al.(2024)]{Douziech2024}Douziech, M., Besseau, R., Jolivet, R., et al., 2024. Life cycle assessment of prospective trajectories: A parametric approach for tailor-made inventories and its computational implementation. J. Ind. Ecol. 28, 25--40.

\bibitem[Baudais et al.(2023)]{Baudais2023}Baudais, B., Ben Ahmed, H., Jodin, G., et al., 2023. Life Cycle Assessment of a 150~kW Electronic Power Inverter. Energies 16 (5), 2192.

\bibitem[Braunwarth et al.(2015)]{Braunwarth2015}Braunwarth, L., Amrhein, S., Schreck, T., et al., 2015. Ecological comparison of soldering and sintering as die-attach technologies in power electronics. J. Clean. Prod. 102, 408--417.

\bibitem[Lesaulnier et al.(2026)]{Lesaulnier2026}Lesaulnier, T., Jodin, G., Le Goff Latimier, R., et al., 2026. Optimal sizing based on environmental and economic life-cycle criteria applied to a static DC circuit breaker. Clean. Environ. Syst. 22, 100478.\rvd{10}

\bibitem[Wernet et al.(2016)]{Wernet2016}Wernet, G., Bauer, C., Steubing, B., et al., 2016. The ecoinvent database version 3 (part I): overview and methodology. Int. J. Life Cycle Assess. 21, 1218--1230.

\bibitem[STMicroelectronics(2026)]{STMicroelectronics2026}STMicroelectronics, 2026. 1200~V power transistors, datasheets. \href{https://www.st.com/en/power-transistors/1200v/documentation.html}{st.com/en/power-transistors/1200v}\rvd{37}

\end{thebibliography}
\end{document}